\documentclass[aps,prl,reprint,superscriptaddress,nofootinbib,longbibliography,floatfix]{revtex4-2}
\usepackage{amsmath,amssymb,graphicx}
\usepackage[colorlinks=true,allcolors=blue]{hyperref}
\newcommand{\E}{\mathbb E}
\newcommand{\sech}{\operatorname{sech}}
\newcommand{\diag}{\operatorname{diag}}
\newcommand{\sgn}{\operatorname{sgn}}
\makeatletter
\renewcommand{\frontmatter@abstractwidth}{486pt}
\makeatother
\hypersetup{pdftitle={A Critical Tail Index for the Disappearance of Linear Chaos in L\'evy Networks}}
\hypersetup{pdfauthor={Haoyu Albert Wang, Yuxiu Shao, Wei P. Dai}}
\newcommand{\authoremail}[1]{\href{mailto:#1}{#1}}
\AddToHook{cmd/frontmatter@author@produce@script/after}{
  \begingroup
    \vspace{3pt}\centering\footnotesize\hypersetup{hidelinks}
    \authoremail{haoyuwang18@fudan.edu.cn}\quad
    \authoremail{Yuxiu.SHAO@univ-cotedazur.fr}\quad
    \authoremail{weidai@fudan.edu.cn}\par
  \endgroup
}

\begin{document}
\title{A Critical Tail Index for the Disappearance of Linear Chaos in L\'evy Networks}
\author{Haoyu Albert Wang}
\affiliation{Research Institute of Intelligent Complex Systems, Fudan University}
\affiliation{Institute of Science and Technology for Brain-Inspired Intelligence, Fudan University}
\author{Yuxiu Shao}
\affiliation{Universit\'e C\^ote d'Azur, Laboratoire J.~A.~Dieudonn\'e, Parc Valrose, 06108 Nice Cedex 2, France}
\author{Wei P. Dai}
\affiliation{Research Institute of Intelligent Complex Systems, Fudan University}
\begin{abstract}
Increasing synaptic gain can drive random recurrent networks into chaos,
yet saturation narrows each neuron's sensitive response window.
We study this competition in synchronous networks with heavy-tailed
L\'evy $\alpha$-stable couplings. At any finite size, sufficiently high
gain quenches linear chaos for almost every coupling matrix and initial state.
In the thermodynamic limit, the Cauchy index $\alpha=1$ separates two
distinct regimes. For $\alpha<1$, saturation ultimately suppresses
linear chaos, with the exit gain diverging as $\alpha\to1^-$.
For $\alpha\geq1$, linear chaos persists at arbitrarily high gain.
At the Cauchy index, multistep amplification through weak connections
causes the perturbation growth rate to rise as the double logarithm of gain.
For $\alpha<1$, the loss of linear chaos does not guarantee predictability.
Rare paths can amplify arbitrarily small initial perturbations into sign
reversals that spread to a nonzero fraction of neurons.
\end{abstract}
\maketitle

\noindent In the classical continuous-time random network, chaos emerges at a
critical gain \cite{Sompolinsky1988,Kadmon2015}, and the largest
Lyapunov exponent continues to grow well above onset even as more
neurons saturate \cite{Sompolinsky1988,Engelken2023}. Increasing the
gain steepens the neuronal response near threshold but narrows the
range of inputs to which a neuron is sensitive. A strong connection
can transmit a large perturbation while driving the receiving neuron
into saturation. With synchronous updates, a neuron can jump directly
from one saturated state to the other, skipping the sensitive range
altogether. Can saturation then impose an \emph{upper} boundary on the
chaotic phase?

\begin{figure*}[t]
\centering\includegraphics[width=\textwidth]{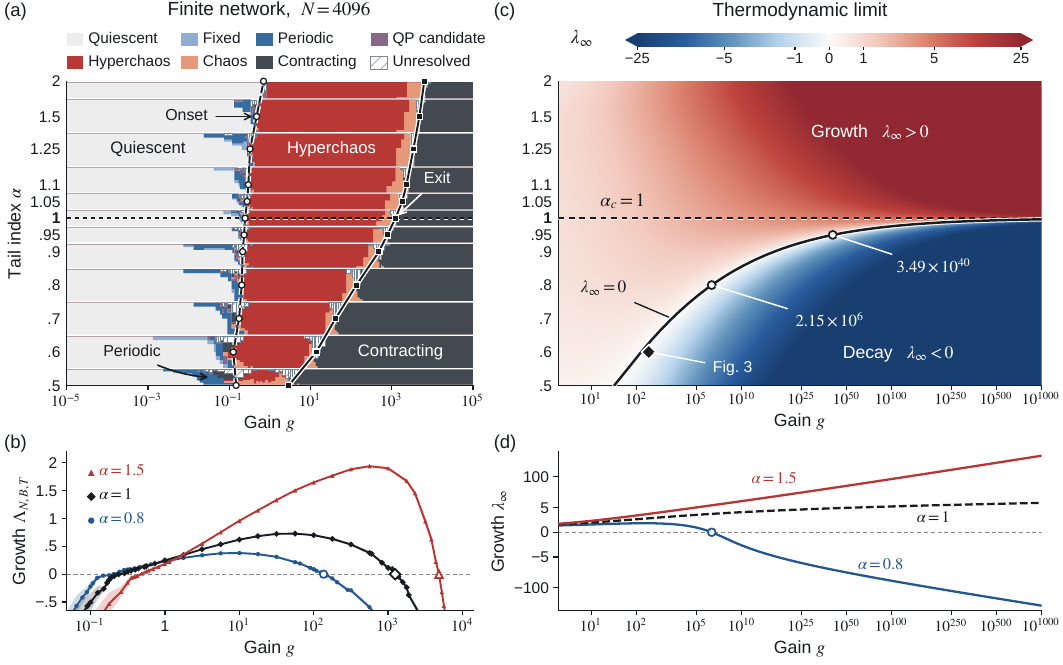}
\caption{\label{fig:fate}\textbf{From the onset of linear chaos to its disappearance.}
(a) Heights give fractions of trajectories in each regime.
Circles and squares mark first upward and last downward zeros of
mean growth. QP denotes a quasiperiodic candidate.
(b) Gain sweeps with pointwise 95\% intervals over eight matrices
per index, two starts each, $(B,T)=(192,384)$.
Panels (a,b) use single-precision matrix products. At $\alpha=.5$
the exit in (a) shifts from $2.93$ to $3.44$ in a matched
double-precision scan near the crossing (Table~S2).
(c) Thermodynamic growth with independently computed zero contour.
The diamond marks $(.6,256)$ in Fig.~\ref{fig:survive}.
(d) Same indices as (b), inverse hyperbolic sine ordinate.
Open markers in (b,d) denote exits. The maps share an ordinate
compressed above $1.1$. Gain is logarithmic at left and double
logarithmic at right.}
\end{figure*}

A hint of such a boundary comes from networks with heavy-tailed
couplings, where the tail index is known to influence the onset of
chaos \cite{Wardak2022,Xie2025}. Xie \emph{et al.}~\cite{Xie2025}
observed that the largest Lyapunov exponent decreases at high gain
for tail indices below one. Whether this decline leads to a zero
crossing, and whether such a crossing survives in the thermodynamic
limit, remain open questions. We show that increasing the gain further
can drive finite L\'evy networks out of linear chaos and determine how
the exit gain scales with network size. In the thermodynamic limit,
whenever linear chaos exists, its upper boundary is finite if and
only if the tail index is below one.

\emph{Two boundaries.}---Consider the synchronous map \cite{Cessac1994}
\begin{equation}
 x_{t+1}=\tanh(gWx_t),\qquad W_{ij}=N^{-1/\alpha}S_{ij},
 \label{eq:model}
\end{equation}
where $W$ is fixed. Its entries are independent, with
$\E e^{ikS_{ij}}=e^{-|k|^\alpha}$, $0<\alpha\le2$.
Writing $D(h)=\sech^2h$, a tangent obeys
$q_{t+1}=g\diag[D(gWx_t)]Wq_t$.
An independent row projects $q$ onto a stable variable
of scale $N^{-1/\alpha}\|q\|_\alpha$, with
$\|q\|_\alpha=(\sum_i|q_i|^\alpha)^{1/\alpha}$
\cite{Stable1994}. We measure
\begin{equation}
 \Lambda_{N,B,T}=\frac1T\E\log
 \frac{\|q_{B+T}\|_\alpha}{\|q_B\|_\alpha},
 \label{eq:measurement}
\end{equation}
discarding $B$ steps and averaging over matrices and starts.
Unless specified, the initial tangent is an independent standard Gaussian vector.
Below one this size is a quasi-norm. The gains with
$\Lambda_{N,B,T}>0$ have upper edge $g^+_{N,B,T}$ if nonempty.

At every sampled index, mean growth crosses zero in both
directions [Fig.~\ref{fig:fate}(a,b)]. Indeed, almost surely
the finitely many fields $(Ws)_i$ at sign vectors $s$
avoid zero \cite{Hirsch1994}. At high gain neighborhoods of the sign vectors
map contractively into one another. For almost every matrix and initial state,
sufficiently large gain sends the first iterate into these
neighborhoods and the orbit approaches a cycle
(Supplemental Material, SM \cite{Supplement}).

For $B=O(T)$ the thermodynamic growth rate
$\lambda_\infty=\lim_{T\to\infty}\lim_{N\to\infty}\Lambda_{N,B,T}$
also describes a randomly chosen neuron. Its log response per
step converges in probability to $\lambda_\infty$.
We call $\lambda_\infty>0$ \emph{linear chaos}.
The upper boundary $g_\infty^+$ runs to infinite gain
as $\alpha$ approaches one from below [Fig.~\ref{fig:fate}(c,d)].

\begin{figure*}[t]
\centering\includegraphics[width=0.98\textwidth]{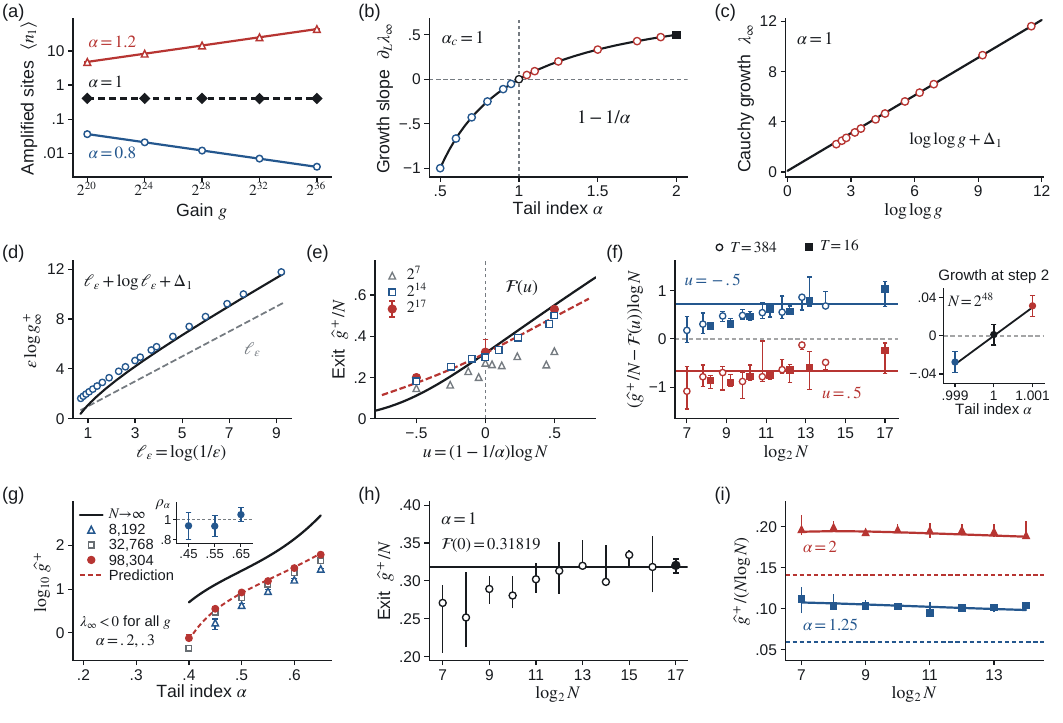}
\caption{\label{fig:critical}\textbf{Why the transition occurs at the Cauchy index.}
(a) Receivers amplifying one input. Symbols sample one column
at $N=10^{18}$ with independent signs. Lines give Eq.~\eqref{eq:single}.
(b,c) Growth slope at $L=\log g=10^5$ and the Cauchy growth law.
Lines give the asymptotes in Eqs.~\eqref{eq:slope} and \eqref{eq:cauchy},
with $\Delta_1=1+\log K_1$. Circles use the high-gain approximation
to the joint field recursion (steps 513--1024), independent of
the path optimization. The square in (b) marks the Gaussian endpoint.
(d) Numerical upper zeros (circles), Eq.~\eqref{eq:edge} (solid) and
its leading term (dashed), with $\epsilon=1-\alpha$ and $\ell_\epsilon=\log(1/\epsilon)$.
In (e--i), $\widehat g^+$ denotes the numerically estimated exit gain.
(e) The limiting scaling function $\mathcal F(u)$ [Eq.~\eqref{eq:crossover}] (black)
and first-order prediction at $N=2^{17}$ (dashed).
(f) Scaled exit shifts and the first-order correction coefficient
$\mathcal F_1(u)$ [Eq.~\eqref{eq:crossover}] (lines).
Symbols at shared sizes are offset. Inset, conditional sampling at
$N=2^{48}$ and $g/N=\mathcal F(0)$ with a controlled saturation cutoff
shows that the mean second log increment changes sign between
$\alpha=0.999$ and $1.001$. The line gives the marked-sum prediction (SM).
(g) Fixed-network exits, thermodynamic limit (black) and prediction
at $N=98\,304$ (red dashes). No exit detected at $(\alpha,N)=(.4,8192)$.
Inset, growth shift from $8192$ to $98\,304$ neurons divided
by its prediction and averaged over gains at each held-out $\alpha$.
(h,i) Horizontal lines give asymptotes. Solid curves in (i) use
$H_\alpha$ at each $N$. Exits use $(B,T)=(128,384)$
except $(1,16)$ for $2^{17}$ in (e) and squares in (f).
Bars give pointwise 95\% intervals, conditional on detection for roots.}
\end{figure*}

\emph{One step.}---A perturbation propagates through the network
along paths. The simplest case, a path of length one, already
reveals the competition between amplification and saturation.
As $g$ increases, $\tanh(gh)$ approaches $\sgn h$. Its derivative
has height $g$ in a layer of width $O(1/g)$.

Perturb one input $j$ in a pattern of independent random signs.
Among the $O(g^\alpha)$ bonds strong enough to amplify it,
only a fraction of order $1/g$ reach sensitive neurons.
Accounting for each bond's contribution to the receiving
field gives, for $1\ll g\ll N^{1/\alpha}$ and $0<\alpha<2$,
\begin{equation}
 \E n_1=\E\sum_i\mathbf1_{\{gD(g[Wx]_i)|W_{ij}|>1\}}
 \sim\frac{K_\alpha}{\alpha}g^{\alpha-1}.
 \label{eq:single}
\end{equation}
Here $K_\alpha=2c_\alpha\phi_\alpha\,\mathrm B(1/2,\alpha)$,
$c_\alpha=\Gamma(1+\alpha)\sin(\pi\alpha/2)/\pi$, and
$\phi_\alpha=\Gamma(1+1/\alpha)/\pi$ is the density of $S$ at zero.
For $\alpha<1$, saturation dominates and the expected count
falls with gain, whereas for $\alpha>1$ it rises
[Fig.~\ref{fig:critical}(a)]. At $\alpha=1$, the powers cancel
and the count tends to $K_1=4/\pi^2<1$.

\emph{Many steps.}---Each sender was a receiver one step earlier.
Along a path, gains multiply, so a later gain can more than offset an earlier loss.
To sum over all paths reaching a typical neuron, we trace its inputs backward.
For any fixed depth and positive cutoff on $|w|$, the probability of
revisiting a neuron vanishes as $N\to\infty$.
Removing the cutoff yields a limiting tree (SM).

For $0<\alpha<2$, incoming weights are Poisson jumps of intensity
\mbox{$\nu(dw)=c_\alpha|w|^{-1-\alpha}dw$}.

The subtrees supply independent copies $(X_j,U_j)$ of the state--tangent pair.
At the root,
\begin{equation}
\begin{gathered}
Y=\sum_j w_jX_j,\qquad X=\tanh(gY),\\
U=gD(gY)\sum_j w_jU_j,
\end{gathered}
\label{eq:tree}
\end{equation}
with symmetric compensation when needed.
The same weights transmit the perturbation and set the receiver's sensitivity through $Y$.

Let $J_\pi$ be the product of $gD(gY)|w|$ along path $\pi$.
For independent standard Gaussian perturbations at the leaves,
the root variance conditional on the weights and states is $\sum_\pi J_\pi^2$.
To distinguish a few strong paths from many weaker ones, we define the path moment
\[
M_t(p)=\mathbb E\sum_{|\pi|=t}J_\pi^p,\qquad \alpha<p<1+\alpha.
\]
Larger $p$ favors stronger paths.
Let $R_p$ denote the asymptotic growth factor of $M_t(p)$ per step.

Each step contributes a factor $[gD(gY)|w|]^p$ to $J_\pi^p$,
so the bond measure enters as
$|w|^p\nu(dw)=c_\alpha|w|^{p-\alpha-1}dw$.
On the active stationary branch, inserting a bond leaves an independent residual field $s_*S$~\cite{LastPenrose2017},
with $s_*^\alpha=\mathbb E|\tanh(gs_*S)|^\alpha$.
Changing variables from $w$ to its field contribution $wX$ separates sender and receiver.
For $\alpha<p<1+\alpha$, the resulting rank-one kernel has a single nonzero eigenvalue,
\begin{equation}
\boxed{
\begin{aligned}
R_p
&=\lim_{t\to\infty}M_t(p)^{1/t}\\
&=c_\alpha g^p\int_{\mathbb R}
\frac{D(gy)^p\,\mathbb E|y-s_*S|^{p-\alpha-1}}
{|\tanh(gy)|^{p-\alpha}}\,dy.
\end{aligned}
}
\label{eq:kernel}
\end{equation}
On the stationary tree, the rank-one structure gives
$M_{t+1}(p)=R_pM_t(p)$ for $t\geq1$ (SM, Eq.~(S11)).
Thus $F(p)=\log R_p$ is the growth exponent of the path moment.
For $0<\alpha<2$, the typical growth rate is
\begin{equation}
\boxed{
\displaystyle
\lambda_\infty=
\min_{\substack{\alpha<p<1+\alpha\\p\leq2}}
\frac{F(p)}{p}
}.
\label{eq:v}
\end{equation}
Let $p_*$ be the minimizer. The conditional Gaussian law gives
$\mathbb E|U_t|^\alpha\propto\mathbb E(\sum_\pi J_\pi^2)^{\alpha/2}$,
with exponential rate $\alpha\lambda_\infty$ (SM).
The upper bound $\lambda_\infty\leq F(p)/p$ follows from Jensen's inequality and
\mbox{$(\sum_\pi J_\pi^2)^{p/2}\leq\sum_\pi J_\pi^p$}.

For the lower bound, take $\alpha<p<p_*$.
The expected count of paths with $t^{-1}\log J_\pi$ near $F'(p)$
has limiting exponent $\Sigma(p)=F(p)-pF'(p)>0$
as the tolerance shrinks~\cite{Biggins1977}.
A second-moment estimate accounting for shared ancestors
shows that this exponent is attainable to arbitrary accuracy
with nonvanishing probability (SM). Since squared gains add in the conditional variance,
\[
 \lambda_\infty\geq F'(p)+\frac{\Sigma(p)}2
 =\frac{F(p)}p-\left(\frac1p-\frac12\right)\Sigma(p).
\]
Taking $p\uparrow p_*$ recovers Eq.~\eqref{eq:v}, since either
$\Sigma(p_*)=0$ or~$p_*=2$.
Paths whose log gain per step exceeds $\lambda_\infty$ by any fixed
amount are exponentially rare.

To locate the minimum at high gain, consider Eq.~\eqref{eq:kernel} at fixed $p$.
The factor $g^p$ competes with the $1/g$ width of the sensitive layer,
giving $F(p)/p=(1-1/p)\log g+O(1)$.
The leading term favors $p$ close to $\alpha$,
where the contribution of weak bonds diverges.
The small-$|w|$ part of $|w|^p\nu(dw)$ contains the pole
\[
\int_0^1 w^{p-\alpha-1}dw
=\int_0^\infty e^{-(p-\alpha)\ell}d\ell
=\frac{1}{p-\alpha},
\]
where $\ell=-\log|w|$.

For $p=\alpha+\beta$ near the pole,
$R_p\sim K_\alpha g^{\alpha-1+\beta}/\beta$ at high gain.
Minimizing $F(p)/p$ gives $p_*-\alpha\sim\alpha/\log g$.
At $p_*$, the abundance of weak bonds nearly compensates for the small amplitudes they transmit.
Equal intervals of $\ell$ contribute comparably over a range of order $\log g$.
For fixed $0<\alpha<2$ and $g\to\infty$, the resulting
factor of $\log g$ in $R_{p_*}$ yields
\begin{equation}
\boxed{
\begin{aligned}
\alpha\lambda_\infty
={}&(\alpha-1)\log g+\log\log g\\
&+1+\log(K_\alpha/\alpha)+o(1).
\end{aligned}
}
\label{eq:law}
\end{equation}

The first term recovers the competition between amplification and saturation in Eq.~\eqref{eq:single} [Fig.~\ref{fig:critical}(a)].
The $\log\log g$ term reflects the growing range of weak bonds
that can pass a diminished signal on for later amplification.

The limiting slope with respect to $L=\log g$,
including the separately treated Gaussian endpoint $\alpha=2$, is
\begin{equation}
\lim_{L\to\infty}\partial_L\lambda_\infty
=1-\frac{1}{\alpha}.
\label{eq:slope}
\end{equation}
At the Cauchy index $\alpha=1$, the $(\alpha-1)\log g$ term
\mbox{vanishes, leaving}
\begin{equation}
\lambda_\infty(g,1)=\log\log g+\Delta_1+o(1),
\label{eq:cauchy}
\end{equation}
where $\Delta_1=1+\log K_1$.
The mean number of direct amplifiers tends to $4/\pi^2<1$,
yet the growth rate increases without bound.
A high-gain expansion of the joint field recursion independently recovers both laws (SM).
Iterating the recursion in this approximation gives the circles in Fig.~\ref{fig:critical}(b,c).

At high gain in the thermodynamic limit, typical perturbations decay for $\alpha<1$
and grow for $\alpha\geq1$ [Fig.~\ref{fig:fate}(c,d)].
At sufficiently small indices, including $0.2$ and $0.3$,
typical growth is negative at every gain [Fig.~\ref{fig:critical}(g), SM].
For $\epsilon=1-\alpha>0$ sufficiently small,
the competition between $-\epsilon\log g$ and $\log\log g$
yields a strict upper zero (SM).
Writing $\ell_\epsilon=\log(1/\epsilon)$, we find as $\epsilon\downarrow0$
\begin{equation}
\epsilon\log g_\infty^+
=\ell_\epsilon+\log \ell_\epsilon+\Delta_1+o(1).
\label{eq:edge}
\end{equation}
Raising $\alpha$ from $0.8$ to $0.95$ shifts the exit by more than
34 orders of magnitude [Figs.~\ref{fig:fate}(c) and \ref{fig:critical}(d)].

\emph{How finite networks approach the transition.}---In the
thermodynamic limit, $\alpha=1$ separates growth from decay
at high gain [Fig.~\ref{fig:fate}(c,d)]. At $N=4096$, however,
growth crosses back below zero for $\alpha=0.8$, $1$, and $1.5$
alike [Fig.~\ref{fig:fate}(b)].

For fixed $\alpha>1$, the thermodynamic growth rate diverges
with gain, so the high-gain exit is entirely a finite-size effect.

At high gain, approximately $2\phi_\alpha N/g$ neurons satisfy
$|g(Wx)_i|\leq1$. When $g$ is of order $N$, the sensitive
layer becomes as narrow as the spacing between fields near
zero, leaving only $O(1)$ sensitive neurons. Growth then
depends on how close these neurons are to threshold and
how much of the perturbation reaches them.

For fixed $r=g/N>0$ and $B,T\geq1$, the rescaled fields
$N|(Wx)_i|$ converge to a Poisson process $\{z_k\}$ of
intensity $2\phi_\alpha$, with independent marks $S_k\sim S$
representing normalized incoming perturbations. Define
\[
  H_\alpha(r)=\frac{1}{\alpha}\mathbb E\log
  \sum_k |S_kD(rz_k)|^\alpha.
\]
Writing $gN^{-1/\alpha}=re^u$ with
$u=(1-1/\alpha)\log N$ gives~(SM)
\begin{equation}
  \Lambda_{N,B,T}=u+\log r+H_\alpha(r)+o(1).
  \label{eq:finite}
\end{equation}

For fixed $\alpha>1$, $u$ diverges with $N$. Growth thus
persists even with only $O(1)$ sensitive neurons.
The exit requires larger gains, where the field closest
to zero sets the leading saturation loss,
$H_\alpha(r)=-r/\phi_\alpha+O(1)$.
Balancing this loss against $u$ gives~(SM)
\[
  g^+_{N,B,T}\sim
  \phi_\alpha(1-1/\alpha)N\log N.
\]
Measured exits follow the finite-size predictions but remain
well above their asymptotes [Fig.~\ref{fig:critical}(i)].

The prefactor of $N\log N$ vanishes as $\alpha$ approaches
one. Once $u=O(1)$, the exit returns to gains of order $N$,
defining a critical window of width $O(1/\log N)$ in $\alpha$.
Let $\mathcal F(u)$ be the unique positive root in $r$ of
\mbox{$u+\log r+H_1(r)=0$}. Within this window,
\begin{equation}
  \frac{g^+_{N,B,T}}{N}
  =\mathcal F(u)+\frac{\mathcal F_1(u)}{\log N}
  +O((\log N)^{-2}).
  \label{eq:crossover}
\end{equation}
The leading correction narrows the gap between scaled exits
on either side of $\alpha=1$, since
$\operatorname{sgn}\mathcal F_1(u)=-\operatorname{sgn}u$
[Fig.~\ref{fig:critical}(e,f), Figs.~S5,S7].
At $\alpha=1$,
$g^+_{N,B,T}\sim\mathcal F(0)N\simeq0.31819N$,
leaving just $2/[\pi\mathcal F(0)]\simeq2$ sensitive neurons
on average [Fig.~\ref{fig:critical}(h)].

The scaled exits converge even as the growth rates at
those exits move apart. Fix $u$ and set
$\alpha_N=(1-u/\log N)^{-1}$.
At the finite-network exit, mean growth vanishes.
At the same parameters, Eqs.~\eqref{eq:law} and~\eqref{eq:crossover}
give
\[
  \lambda_\infty(g^+_{N,B,T},\alpha_N)
  =\log\log N+u+\Delta_1+o(1).
\]
Along this moving boundary, the number of sensitive neurons
remains of order unity while the growth-rate gap diverges.
Convergence near one is strongly nonuniform.

For fixed $\alpha<1$ with a strict last downward crossing,
the exit approaches a finite $g^+_\infty$ as $N\to\infty$ followed by
$T\to\infty$, with $1\leq B(T)=O(T)$ (SM).
Near this fixed gain, the number of sensitive neurons
grows linearly with $N$.
Yet at $\alpha=0.5$ and $(B,T)=(128,384)$, even
$131\,072$ neurons give an exit near $8.8$, far below
$g^+_\infty\simeq26.3$. At $g=24$, perturbations decay
despite over 7000 sensitive neurons on average and a
positive matched-window prediction [Fig.~S6(b,c)].

Counting sensitive neurons probes a single step.
Sustained growth depends on cumulative gains along paths
[Eq.~\eqref{eq:v}]. For $\alpha<1$, the minimizer $p_*$ is interior,
so $\Sigma(p_*)=0$. As the log gain per step approaches
$\lambda_\infty$ from below, the exponential growth rate
of the expected path count vanishes.
A finite network can thus miss the rare paths that sustain
growth even when sensitive neurons are abundant.

To estimate this deficit, we adapt the cutoff argument of
Brunet and Derrida~\cite{Brunet1997} to the stationary tree.
Confining relative log amplitudes to a moving interval of
width $H$ reduces the propagation speed by
$\pi^2F''(p_*)/(2p_*H^2)$ to leading order (SM).
For $N$ independent trees sampled to a depth of order $H^2$
with biased initialization (SM), the effective width satisfies
\[
  p_*H_N=\log N+2\log\log N+O(1).
\]

We thus conjecture that near a simple exit, for suitable
windows growing with $N$ ($T\to\infty$, $1\leq B=O(T)$),
recurrent networks obey
\[
  \lambda_\infty-\Lambda_{N,B,T}
  \simeq
  \frac{\pi^2p_*F''(p_*)}
       {2(\log N+2\log\log N)^2}.
\]
This predicts a slow approach to $g^+_\infty$ from below.

We test this approximation at fixed $(B,T)=(128,384)$
over the simulated sizes. The corrected boundary at
$N=98\,304$ tracks measured exits well below the
thermodynamic limit [Fig.~\ref{fig:critical}(g)].
Differencing growth rates between $8192$ and $98\,304$
neurons eliminates $\lambda_\infty$.
For each held-out index ($0.45$, $0.55$, $0.65$),
the ratio of measured to predicted increases, averaged
over 16 gains, was within $7\%$ of unity
[Fig.~\ref{fig:critical}(g), inset].

\begin{figure*}[!t]
\centering\includegraphics[width=\textwidth]{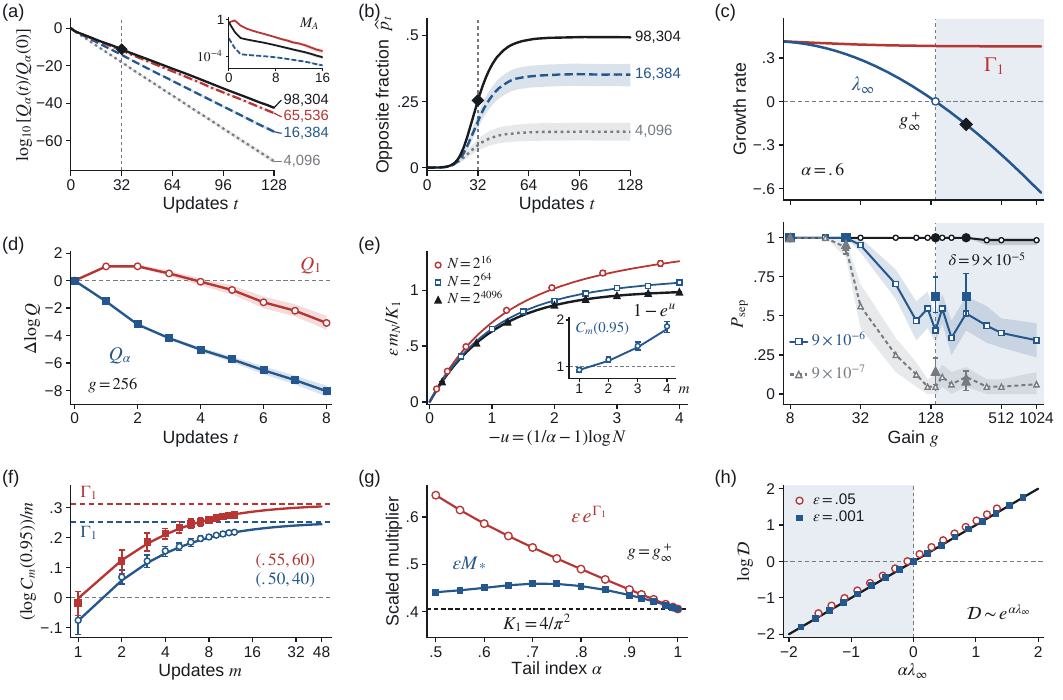}
\caption{\label{fig:survive}\textbf{Rare responses and the spread of sign reversals.}
(a)~Mean log change of $Q_\alpha$ over 128 steps for four sizes.
Inset, the first 16 steps of the mean absolute response $M_A(t)$
capped per site at $A=0.01$ (blue), 1 (black) and 100 (red) for $N=98\,304$.
(b)~Fraction oppositely saturated at $b=0.95$ and $\delta=9\times10^{-5}$.
Diamonds in (a,b) mark step 32 at $N=98\,304$.
(c)~At $\alpha=0.6$, separation persists across the thermodynamic
exit $g_\infty^+\simeq140$ (vertical line). Top, thermodynamic growth rates.
At $N=65\,536$, mean growth of $Q_\alpha$ over 128 steps crosses
zero between $g=24$ and 32 [Fig.~S4(a)]. Bottom, $P_{\rm sep}$ is
the probability that the fraction of oppositely saturated sites
($b=0.95$) averages at least $5\%$ over steps 121--128.
Curves use $N=65\,536$, filled symbols $98\,304$.
(d)~At $N=98\,304$, mean log changes at step one are positive
for $Q_1$ and negative for $Q_\alpha$. By step four both are negative.
Panels (a,b,d) correspond to the diamond in Fig.~\ref{fig:fate}(c),
$(\alpha,g)=(0.6,256)$. The initial tangent in (a,d) is the
rotation derivative with respect to $\delta$ (SM).
(e)~One input reversal at the hard threshold. Colored curves show the
rescaled means at finite $N$. The black curve gives the limit as
$\epsilon=1-\alpha\downarrow0$ at fixed $u<0$ (SM),\\[2pt]
\makebox[\linewidth]{$\displaystyle \frac{\epsilon m_N}{K_1}\longrightarrow 1-e^u.$}\\[2pt]
Here $K_1=4/\pi^2$. At $\alpha=1$, $m_N\sim K_1\log N$.
Circles denote direct row sampling and squares and triangles denote thinning (SM).
Inset, $C_m(0.95)$ at $(\alpha,g)=(0.5,40)$, symbols and line as in (f).
(f)~$m^{-1}\log C_m(0.95)$ approaches $\Gamma_1$ (dashed).
Lines give path integrals, symbols fixed networks ($N=65\,536$).
Pairs denote $(\alpha,g)$.
(g)~At the exit, $e^{\Gamma_1}$ and the optimal one-step multiplier
$M_*=\sup_{0<b<1}C_1(b)$ both diverge as $K_1/\epsilon$.
(h)~One step misses weak bonds that cannot drive both outputs past threshold.
In the critical window, with $L=\log g$ (SM),\\[2pt]
\makebox[\linewidth]{$\displaystyle \mathcal D\equiv\mathrm{e}\cdot(\epsilon L)\,(e^{\Gamma_1}-M_*)
 \sim e^{\alpha\lambda_\infty}\sim(g/g_\infty^+)^{-\epsilon},
 \qquad\epsilon\downarrow0,\qquad \epsilon\log(g/g_\infty^+)=O(1).$}\\[2pt]
The diagonal gives the leading scaling, with the exit at $\mathcal D=1$
in the scaled log gain. Shading in (c,h) marks $\lambda_\infty<0$.
Pointwise 95\% intervals for trajectories use
whole-matrix resampling.}
\end{figure*}

\emph{What has become stable?}---Beyond the exit, a typical
neuron forgets an infinitesimal perturbation. At the diamond
in Fig.~\ref{fig:fate}(c), $(\alpha,g)=(0.6,256)$, we evolved
two copies with the same $W$ and initial differences bounded
by $\delta=9\times10^{-5}$ per site. Write $Q_j(t)=\|q_t\|_j$.
At $N=98\,304$, the geometric mean of $Q_\alpha$ fell by over
11 orders of magnitude in 32 steps, yet a quarter of the sites
were oppositely saturated [Fig.~\ref{fig:survive}(a,b)].

Rare large responses can dominate the mean. Let $U_t$ be the
single-site response to an independent standard Gaussian
initial tangent. For $0<\alpha<1$, restricting Eq.~\eqref{eq:v}
to $p\ge1$ gives the common thermodynamic growth rate of $Q_1$
and the mean absolute response (SM),
\[
 \Gamma_1\equiv\lim_{t\to\infty}\frac{\log\E|U_t|}{t}
 =\min_{1\le p<1+\alpha}\frac{F(p)}p.
\]
When $\lambda_\infty\le0$, $p_*<1$ and $\Gamma_1=F(1)>0$
[Fig.~\ref{fig:survive}(c)]. This distinction requires taking
$N\to\infty$ first, since at fixed $N$ the $T$-step growth
rates of $Q_\alpha$ and $Q_1$ for the same tangent differ by
at most $(1/\alpha-1)\log N/T$ [Fig.~\ref{fig:survive}(d), SM].

A neuron's output, however, is bounded. For $\lambda_\infty<0$,
capping each response at any fixed $A>0$ before averaging
reverses the sign of growth,
\begin{equation}
 \begin{aligned}
  \E|U_t| &= e^{\Gamma_1 t+o(t)},\\
  \E\min(A,|U_t|) &= e^{-I(0)t+o(t)}.
 \end{aligned}
 \label{eq:mean}
\end{equation}
The fraction of sites above the cap decays at the same rate
$I(0)=-\min_{\alpha<p<1+\alpha}F(p)>0$ (SM). The capped mean
also decays in finite networks [Fig.~\ref{fig:survive}(a), inset].

Equation~\eqref{eq:mean} caps the response only at readout.
In the network, each saturated output becomes an input to
other neurons and can trigger further reversals.

In the hard-threshold map $s'=\sgn(Ws)$, let $m_N$ be the
mean number of outputs that switch when one of $N$ independent
random signs is reversed \cite{Kusmierz2020,Keup2021}.
A bond $w$ switches its receiver precisely when the residual
field has magnitude below $|w|$. A reversal can sweep the
field across the narrow interval around threshold where the
derivative is large. For $0<\alpha<1$,
the integrated slope counts the same crossings in the high-gain
limit (SM),
\begin{equation}
 \lim_{g\to\infty} e^{\Gamma_1}
 =\lim_{N\to\infty}m_N
 =m_\infty(\alpha)=\frac{2\tan(\pi\alpha/2)}{\pi\alpha}.
 \label{eq:sign}
\end{equation}
One reversal thus switches more than one output on average
even as the count of direct amplifiers in Eq.~\eqref{eq:single}
vanishes. As $\alpha\uparrow1$, the same variable $u$ that
governs the exit also sets the finite-size cutoff of $m_N$
[Fig.~\ref{fig:survive}(e)].

At finite gain, outputs of the same sign can differ enough in
amplitude to trigger later reversals. On a stationary
background, impose sparse reversals between $-b$ and $b$
($0<b<1$). Count sites with opposite signs and both magnitudes
above $b$ (opposite saturation). In the limit of vanishing
initial reversal density, $C_m(b)$ is the mean count after
$m$ steps per imposed reversal (SM). At $(\alpha,g)=(0.5,40)$,
$C_1(0.95)<1<C_2(0.95)$ [Fig.~\ref{fig:survive}(e), inset].

Each interior step contributes a factor $R_1$ to the mean
number of zero crossings along a path. For $p_*\le1$, the
endpoint constraints leave the exponential rate unchanged (SM),
so the mean reversal count grows at the same rate as the mean
absolute linear response [Fig.~\ref{fig:survive}(f)],
\begin{equation}
 \boxed{\lim_{m\to\infty}\frac{\log C_m(b)}m=\Gamma_1>0
 \quad(p_*\le1)}.
 \label{eq:same}
\end{equation}
In the critical window the multistep and optimal one-step
multipliers both diverge, yet their vanishing difference
marks the exit to leading order in the scaled log gain
[Fig.~\ref{fig:survive}(g,h)].

To study small initial errors, take i.i.d.\ pairs $(X_0,X'_0)$
across sites, independent of $W$, with equal marginals,
\mbox{$0<\E|X_0|^\alpha<\infty$} and $\mathbb P(X_0\ne X'_0)>0$.
For Gaussian marginals of standard deviation $\sigma>0$, the
bounded rotation (SM, Eq.~(S48)) with $0<\theta<1$ ensures
\mbox{$|X_0-X'_0|\le\delta=\sigma\theta$}.

Let $p_t(\delta)$ be the thermodynamic fraction of oppositely
saturated sites at step $t$. For $\delta<2b$, $p_0(\delta)=0$,
but the first update can generate reversals.

While the copies remain close,
$m$-step blocks with $C_m(b)>1$ amplify this fraction. For
distant copies, the joint field law keeps it bounded away
from zero. Such blocks exist throughout the active branch
for $0<\alpha<1$, giving persistent separation (SM),
\begin{equation}
 \liminf_{\delta\downarrow0}\liminf_{t\to\infty}p_t(\delta)>0.
 \label{eq:separation}
\end{equation}

For sufficiently small fixed $\eta$, let $\tau_\eta(\delta)$
be the first time $p_t(\delta)\ge\eta$.

Integrating the linear response along the rotations yields
a lower bound on the separation time (SM),
\[
 2b\,p_t(\delta)\le\E|X_t-X'_t|\le\delta\,\E|U_t|.
\]

For $\lambda_\infty\le0$, the rare paths that dominate the
mean amplify the initial difference to order unity on the
time scale $t_1$ set by $\delta e^{t_1 F'(1)}=1$. The
resulting reversals can spread at rates approaching $\Gamma_1$.
While they remain dilute, we obtain, to exponential accuracy,
\[
 \ifdefined\XeTeXversion
  \font\responsebraces=cmex9 at 10pt
  \textfont\symlargesymbols=\responsebraces
 \fi
 \underbrace{e^{-t_1[F'(1)-\Gamma_1]}}_{\text{fraction at }t_1}
 \ \underbrace{e^{(t-t_1)\Gamma_1}}_{\text{spread factor}}
 \ \simeq\delta e^{t\Gamma_1}.
\]
Faster paths produce reversals earlier but at fewer sites.
The two effects compensate, so $F'(1)$ drops out and the
bound is attained to leading order (SM),
\begin{equation}
 \boxed{\tau_\eta(\delta)\sim\frac{\log(1/\delta)}{\Gamma_1}}
 \qquad(\delta\downarrow0).
 \label{eq:time}
\end{equation}
Figure~S3(f) compares the predicted slope with finite-network
measurements.

\emph{Discussion.}---At the onset of chaos, recurrent amplification
overcomes dissipation. At high gain, the same amplification drives
neurons into saturation. In finite networks, saturation ultimately
prevails. In the thermodynamic limit, however, the exit gain diverges
as $\alpha\to1^-$. Linear chaos can thus persist even as neuronal
responses approach the binary threshold limit.

At the Cauchy index, fewer than one neuron on average directly
amplifies a given input. Extrapolating this one-step count would
suggest that perturbations die out. Along a path, however,
amplification at a neuron near threshold can more than compensate for
attenuation by a weak connection several steps earlier. As the gain
increases, the steeper response near threshold allows progressively
weaker connections to contribute to propagation. Their cumulative
effect accounts for the double-logarithmic growth of the perturbation
growth rate.

The same sensitivity near threshold links infinitesimal amplification
to discrete sign reversals. Beyond the exit, typical linear responses
decay, yet rare paths can amplify a small initial difference enough
to drive a neuron into opposite saturation in two nearby
trajectories. The resulting difference in its output is of order
unity and can trigger further reversals. In this way, arbitrarily
close initial states can evolve into macroscopically distinct
patterns of activity.

The nearly binary response at high gain captures the all-or-none
character of neuronal firing. In spiking circuits, suppressing a
single spike can redirect activity despite infinitesimal
stability~\cite{Monteforte2012}, a phenomenon reminiscent of stable
chaos~\cite{Politi1993,Zillmer2006}. Whether membrane integration and
reset preserve the Cauchy threshold remains open. Our finite-time
tests also leave the eventual attractor of a given network
undetermined. Even beyond the upper boundary of linear chaos, the
spread of sign reversals can still limit predictability.

\begin{acknowledgments}
We thank OpenAI Codex for assistance with some key steps in
the mathematical derivations. We also used Codex to help
write code, run numerical experiments, prepare figures, and
draft parts of the manuscript.
\end{acknowledgments}

\end{document}